\PassOptionsToPackage{table,dvipsnames}{xcolor}
\documentclass[sigconf,nonacm]{acmart}

\setcopyright{cc}
\setcctype{by}
\copyrightyear{2027}
\acmYear{2027}
\acmDOI{XXXXXXX.XXXXXXX}
\acmConference[ASIA CCS '27]{ACM ASIA Conference on Computer and Communications Security}{2027}{}
\acmBooktitle{ACM ASIA Conference on Computer and Communications Security (ASIA CCS '27)}

\usepackage{minted}
\usepackage{algorithmic}
\usepackage{textcomp}
\usepackage{booktabs}
\usepackage{float}
\usepackage{listings}
\usepackage{makecell}
\usepackage{multirow}
\usepackage{pifont}
\usepackage[most]{tcolorbox}
\usepackage{tikz}
\usepackage{enumitem}
\usepackage{subcaption}
\usepackage{diagbox}
\usepackage{tabularx}
\usepackage{array}
\usetikzlibrary{positioning,arrows.meta}
\definecolor{cyanblue}{RGB}{224,238,255}
\usepackage{soul}
\sethlcolor{yellow}

\definecolor{GoAsmWinner}{RGB}{231,241,248}
\definecolor{lightred}{HTML}{FF6666}
\tcbuselibrary{skins, breakable}

\definecolor{fvreblue}{HTML}{173F5F}

\newtcolorbox{rqbox}{
  enhanced, arc=3mm,
  colback=black!5, colframe=black!45, boxrule=0.6pt,
  left=6pt, right=6pt, top=4pt, bottom=4pt,
  title={\bfseries Research Questions}, coltitle=white,
  colbacktitle=fvreblue, fonttitle=\bfseries,
  attach boxed title to top left={yshift=-2mm, xshift=3mm},
  boxed title style={arc=2mm, colback=fvreblue, boxrule=0pt},
}
\AtBeginDocument{%
  }

\newcommand{\cmark}{{\ding{52}}}
\newcommand{\xmark}{{\ding{55}}}

\begin{document}

\tcbset{
    colframe=blue!50, 
    colback=blue!5,   
    sharp corners,    
    boxrule=0.5mm,    
}

\title{Behind The Assembly Line: Detecting LLM Authorship in Compiled Go Binaries}

\author{Richard A. Dubniczky}
\orcid{0009-0003-3951-1932}
\affiliation{%
  \institution{E\"otv\"os Lor\'and University}
  \city{Budapest}
  \country{Hungary}}
\email{richard@dubniczky.com}

\author{Lajos Balkányi}
\affiliation{%
  \institution{E\"otv\"os Lor\'and University}
  \city{Budapest}
  \country{Hungary}}
 \email{iir2h4@inf.elte.hu}

\author{Tamas Bisztray}
\affiliation{%
  \institution{HUN-REN SZTAKI}
  \city{Budapest}
  \country{Hungary}}
 \email{tamas.bisztray@sztaki.hu}

\author{Norbert Tihanyi}
\orcid{0000-0002-9002-5935}
\affiliation{%
  \institution{Technology Innovation Institute}
  \city{Abu Dhabi}
  \country{United Arab Emirates}}
\email{norbert.tihanyi@tii.ae}

\renewcommand{\shortauthors}{Dubniczky et al.}

\begin{abstract} 
Recent studies have shown that Large Language Models (LLMs) leave distinctive stylistic fingerprints in generated source code. However, little is known about how compilation affects these fingerprints and whether they remain identifiable in compiled binaries. In this paper, we investigate LLM authorship attribution in compiled Go binaries. We introduce LLM-GoAsm, a dataset of 5,000 compilable Go programs generated by five LLMs (GPT-5 Mini, Gemini 2.5 Flash, Grok Code Fast, Llama 4 Scout, and Qwen 3 Coder) across 1,000 task–modifier combinations derived from 327 programming tasks. Each program is provided in four representations: source code, source-linked assembly, simplified source-linked assembly, and non-optimized simplified assembly. We benchmark five traditional classifiers and six fine-tuned transformer models using sliding-window and long-context strategies. On source code, Longformer achieves the highest attribution accuracy (90.21\%), followed by ModernBERT (88.99\%) and  CodeT5 (88.58\%). On assembly representations, the strongest classifiers achieve approximately 60\% accuracy, substantially above the 20\% random baseline, demonstrating that model-specific fingerprints partially survive compilation. Assembly simplification primarily benefits transformer models, while disabling compiler optimizations yields the highest individual classifier accuracy (60.96\%). Combining XGBoost with a fine-tuned CodeT5 encoder further improves attribution accuracy on simplified assembly to 64.32\%, outperforming the stronger individual component by 5.1 percentage points. The dataset, training scripts, and analysis code are made available through the Open Science appendix.
\end{abstract}



\maketitle

\section{Introduction}
\label{sec:intro}

\textit{Authorship attribution} is the task of determining the creator of a given artifact.  Early work studied stylistic differences among human programmers~\cite{omanProgrammingStyleAuthorship1989}.
The use of \textit{large language models} (LLMs) for code generation has raised two related questions: whether a program was written by a human or generated by an LLM~\cite{orelCoDetM4DetectingMachineGenerated2025}, and whether its generating model can be identified. On C source code, Bisztray et al.~\cite{bisztrayKnowWhichLLM2026} reported 95.40\% accuracy in distinguishing five LLMs. Tihanyi et al.~\cite{tihanyiHiddenDNALLMGenerated2026} extended source-level attribution to JavaScript from 20 LLMs and found that attribution remained possible across code variants including minified, obfuscated, and deobfuscated representations.
These studies confirmed that structural signals---captured by \textit{Abstract Syntax Tree} (AST) and data-flow representations---are more persistent than shallow stylometric features, and that these signals remain largely intact even under aggressive code transformations.

A separate validation experiment in the JavaScript study gave an unexpected but very important reason on why authorship attribution is crucial~\cite{tihanyiHiddenDNALLMGenerated2026}. After OpenRouter changed the hosting provider for Qwen2.5-Coder-32B from Nebius/Hyperbolic to DeepInfra, the advertised model name remained unchanged. However, the previously trained five-class BERT classifier correctly identified only 1 out of 500 new Qwen-generated programs (0.2\%). Even when the underlying model remains the same, differences in sampling temperature, quantization, and other inference parameters can significantly alter its behavior. This highlights the importance of authorship attribution in detecting such changes and ensuring the reliability and reproducibility of LLM benchmarking.

Compiled binaries are widely used in production environments, yet LLM authorship attribution has largely been limited to source code. In many real-world scenarios, only compiled binaries are available, making binary-level attribution particularly important. We investigate this problem using Go, a compiled language widely used in security-critical infrastructure and cloud services. Go's self-contained binaries, embedded debugging information, and preservation of source-level structural patterns make it a suitable test bed for this study. A fundamental question remains unexplored: do LLM authorship fingerprints survive compilation, and can they be reliably recovered from disassembled Go binaries? To address this question, we formulate the following research questions:

\begin{rqbox}
\begin{itemize}[leftmargin=1.2em,itemsep=1pt,topsep=2pt]
  \item \textbf{RQ1: Authorship Attribution.} Can conventional
    machine learning and transformer-based classifiers reliably
    attribute LLM-generated Go source code and compiled binaries
    to their generating models?
  \item \textbf{RQ2: Fingerprint Persistence.} To what extent do
    LLM authorship fingerprints survive compilation, and which
    code representations best preserve attribution signals?
\end{itemize}
\end{rqbox}
\subsection{Main contributions}
To address these two research questions, we make the following key contributions:
\begin{itemize}
  \item \textbf{LLM-GoAsm dataset:} We introduce a large-scale dataset of 5,000 compilable Go programs generated by 5 state-of-the-art LLMs for 1,000 task--modifier pairs derived from 327 hand-crafted base tasks. For each program, we provide four complementary representations: original source code, source-linked assembly (raw), simplified source-linked assembly (normalized), and non-optimized simplified assembly. This breadth of representations enables systematic investigation of which signals survive compilation.

  \item \textbf{A comparison across representations:} We evaluate five conventional machine learning classifiers (XGBoost, Random Forest, Linear SVM, Logistic Regression, KNN) and six transformer-based classifiers  (BERT, CodeBERT, CodeT5, Longformer, ModernBERT, Qwen3-4B), including sliding-window and long-context configurations. Longformer achieves 90.21\% attribution accuracy on source code. Although compilation substantially weakens LLM authorship fingerprints, they remain detectable well above the random baseline. Across the three assembly representations, the best individual classifiers achieve accuracies ranging from 58.8\% to 61.0\%, compared with a random baseline of 20\% for five-class attribution. All results use a task-disjoint split, so every validation task is unseen during training.

  \item \textbf{An analysis of what survives compilation:} The best single assembly classifier retains about 58\% of the source-level margin above chance. The surviving signal is largely lexical: XGBoost on instruction unigrams matches or outperforms every fine-tuned encoder on two of the three assembly variants. The signal is spread across the whole binary, and disabling compiler optimizations raises accuracy by only about three percentage points (58.00\% to 60.96\%)

  \item \textbf{A paired evaluation of classifier fusion:} On simplified assembly, combining the class probabilities from XGBoost and a fine-tuned CodeT5 encoder achieves 64.32\% accuracy, compared with 59.23\% for the stronger component on the same programs. The combination only requires tuning a mixing weight, and its gain is statistically significant (McNemar, $p<0.05$) in all nine encoder--representation settings.

  \item \textbf{Open science and reproducibility:} We release the LLM-GoAsm dataset, all training scripts, model checkpoints (on Hugging Face upon final publication), and analysis notebooks to enable future research in compiled-code attribution and forensics: \url{https://github.com/LLM-GoAsm-Dataset}.

\end{itemize}

\textbf{These results provide the first empirical evidence that LLM authorship fingerprints can be recovered from compiled Go binaries}, opening new possibilities for supply-chain security, vulnerability tracking, and AI-generated code forensics. The rest of this paper is organized as follows. Section~\ref{sec:related} reviews related work in authorship attribution, program analysis, and binary forensics. Section~\ref{sec:method} outlines our dataset creation, model training, and evaluation methodology. Section~\ref{sec:experimental_results} presents our experimental results and analysis. Section~\ref{sec:discuss} discusses our findings, their implications, and the limitations of the study, and Section~\ref{sec:conc} concludes the paper.

\section{Related Literature}
\label{sec:related}
Prior studies have performed attribution on Go source code~\cite{kurtukovaComplexCasesSource2022,guoCodeFingerprintsDisentangled2026}. Binary authorship studies have also identified human programmers from compiled executables~\cite{rosenblumWhoWroteThis2011,caliskanWhenCodingStyle2018}. We investigate whether a compiled Go binary can be attributed to the LLM that generated its code. Table~\ref{tab:related_llm_stylometry} summarizes representative experiments.

\begin{table*}[t]
\centering
\footnotesize
\caption{Overview of prior work on code authorship attribution across representations. LLM studies perform model-level (LLM-vs-LLM) attribution; binary studies target human programmers. \#Auth.\ is the number of candidate authors (LLMs or human programmers) in the attribution task; Smp/auth.\ is the number of code samples per candidate author.}
\label{tab:related_llm_stylometry}

\setlength{\tabcolsep}{5.7pt}
\renewcommand{\arraystretch}{1.10}
\setlength{\aboverulesep}{0pt}
\setlength{\belowrulesep}{0pt}
\setlength{\arrayrulewidth}{0.3pt}
\rowcolors{2}{white}{cyanblue!70}
\begin{tabular}{l|c|lc|rlr|lcr}
\toprule
\rowcolor{white}
\textbf{Study} & \textbf{Year} & \textbf{Language(s)} & \textbf{Repr.} & \textbf{\#Auth.} & \textbf{Dataset} & \textbf{Smp/auth.} & \textbf{Best model} & \textbf{Metric} & \textbf{Best (\%)} \\
\midrule
\rowcolor{gray!35}\multicolumn{10}{c}{\strut\bfseries\MakeUppercase{LLM source-code attribution}} \\
Bisztray \textit{et al.}~\cite{bisztrayKnowWhichLLM2026} & 2025 & C & Source & 5 & LLM-AuthorBench & 4{,}000 & CodeT5-Authorship & Acc & 95.40\rlap{$^{a}$} \\
Tihanyi \textit{et al.}~\cite{tihanyiHiddenDNALLMGenerated2026} & 2026 & JavaScript & Source & 20 & LLM-NodeJS & 2{,}500 & CodeT5-JSA & Acc & 88.50\rlap{$^{b}$} \\
Guo \textit{et al.}~\cite{guoCodeFingerprintsDisentangled2026} & 2026 & Python, Java, C, Go & Source & 4 & LLMCSA (LeetCode) & $\sim$11{,}476 & DCAN & F1 & 98.38\rlap{$^{c}$} \\
\specialrule{0.12em}{0pt}{0pt}
\rowcolor{gray!35}\multicolumn{10}{c}{\strut\bfseries\MakeUppercase{Human binary attribution}} \\
Rosenblum \textit{et al.}~\cite{rosenblumWhoWroteThis2011} & 2011 & C/C++ & Binary & 190 & Google Code Jam & $\geq$8 & SVM (CFG + idiom features) & Acc & 51.00\rlap{$^{d}$} \\
Caliskan \textit{et al.}~\cite{caliskanWhenCodingStyle2018} & 2018 & C/C++ & Binary & 100 & Google Code Jam & 9 & Random Forest & Acc & 96.00\rlap{$^{e}$} \\
Ali \textit{et al.}~\cite{aliDoesCodingStyle2025} & 2025 & C++ & Binary & 100 & Google Code Jam & 9 & Random Forest & Acc & 62.89 \\
\specialrule{0.12em}{0pt}{0pt}
\rowcolor{gray!35}\multicolumn{10}{c}{\strut\bfseries\MakeUppercase{LLM BINARY ATTRIBUTION}} \\
\textbf{This work} & 2026 & Go & Source & 5 & LLM-GoAsm & 1{,}000 & Longformer & Acc & 90.21 \\
\textbf{This work} & 2026 & Go & \textbf{Binary} & 5 & LLM-GoAsm & 1{,}000 & XGBoost & Acc & 60.96 \\
\textbf{This work} & 2026 & Go & \textbf{Binary} & 5 & LLM-GoAsm & 1{,}000 & XGBoost + CodeT5 & Acc & \textbf{64.32} \\
\bottomrule
\end{tabular}
\par\smallskip
\parbox{\textwidth}{\raggedright\footnotesize
$^{a}$5-class accuracy over five different LLM families;
$^{b}$the 5-class accuracy over GPT-family models was 95.8\%;
$^{c}$macro-F1, comments included; 92.94\% on comment-free code;
$^{d}$81\% for just 10 authors; $^{e}$83\% for 600 programmers.}
\end{table*}

\subsection{Source-Code Authorship Attribution}
Early work on human authorship attribution relied on hand-crafted metrics~\cite{omanProgrammingStyleAuthorship1989} and byte-level $n$-gram author profiles~\cite{frantzeskouEffectiveIdentificationSource2006,frantzeskouExaminingSignificanceHighlevel2008,frantzeskouIdentifyingAuthorshipByteLevel2007,frantzeskouSourceCodeAuthor2006}, later giving way to AST- and feature-based machine learning that de-anonymizes programmers at scale~\cite{caliskan-islamDeanonymizingProgrammersCode2015} and to deep and graph-based representations of code~\cite{abuhamadLargeScaleLanguageObliviousCode2018,abuhamadLargescaleRobustCode2021,abuhamadCodeAuthorshipIdentification2019, guoMethodSourceCode2022}.

A closely related task separates AI-generated from human-written code~\cite{nguyenGPTSnifferCodeBERTbasedClassifier2024, suhEmpiricalStudyAutomatically2024, panAssessingAIDetectors2024, xuCodeVisionDetectingLLMGenerated2025}.
Both the human-vs-human and human-vs-AI settings are by now well studied. Dedicated surveys cover human authorship attribution in text and code~\cite{koppelComputationalMethodsAuthorship2009, kalgutkarCodeAuthorshipAttribution2020, heAuthorshipAttributionMethods2024}. Our interest lies in the distinct problem of telling one LLM apart from another.
When the AI category is represented by a single model, performance on other generators remains an open question~\cite{suhEmpiricalStudyAutomatically2024}. The next section presents why this is a crucial mistake.

\subsection{LLM Code Stylometry}
While model-level stylistic fingerprints have been investigated for generated text~\cite{mcgovernYourLargeLanguage2024,bittonDetectingStylisticFingerprints2025,kumarageNeuralAuthorshipAttribution2023,huangAuthorshipAttributionEra2025,kumarageSurveyAIgeneratedText2024},
determining \emph{which} LLM produced a given program is a young problem and one that is central to this paper. Bisztray \textit{et al.}~\cite{bisztrayKnowWhichLLM2026}  reported 97.56\% accuracy in distinguishing GPT-4.1 from GPT-4o and 95.40\% in a separate five-model experiment for C, showing that individual LLMs leave separable stylistic fingerprints. This line was subsequently extended to JavaScript, scaling to twenty distinct models and probing robustness to minification, obfuscation, and deobfuscation~\cite{tihanyiHiddenDNALLMGenerated2026}.

Guo \textit{et al.}~\cite{guoCodeFingerprintsDisentangled2026} approached model-level attribution as a representation-disentanglement problem.  Across four LLMs and four languages (including Go), DCAN attains a mean F1 of 92.94\% on comment-free source code and 98.38\% with natural-language comments enabled. 

LLMs have also been investigated as few-shot attributors of code written by human programmers~\cite{choiCanFindYou2025}. Human-written code paraphrased by an LLM can also be traced back to the model that performed the paraphrase~\cite{parkDetectionLLMParaphrasedCode2025}.

\subsection{Authorship Attribution on Compiled Binaries}

Whether stylistic or structural cues survive compilation has been studied almost exclusively for human programmers. Rosenblum \textit{et al.}~\cite{rosenblumWhoWroteThis2011} first showed that control-flow-graph features are recoverable from binaries, and Caliskan \textit{et al.}~\cite{caliskanWhenCodingStyle2018} showed that coding style survives compilation well enough to de-anonymize programmers directly from executables, even after light obfuscation. Later work extended binary authorship analysis with flow-aware neural language models~\cite{songBinMLMBinaryAuthorship2022} and catalogued the features, datasets, and open challenges specific to attributing malicious binaries~\cite{grayIdentifyingAuthorshipMalicious2024}. These studies demonstrate that compilation weakens authorship signals but does not completely eliminate them, allowing human authorship attribution even at the binary level. The question that remains is to what extent attribution is possible for LLM-written code. Table~\ref{tab:related_llm_stylometry} summarizes representative LLM-vs-LLM and human binary attribution studies alongside our work.

\subsection{Positioning This Work}

We close this gap for Go---a language whose self-contained binaries, embedded debugging information, and highly opinionated formatting make it an unusually clean test bed---by evaluating attribution jointly across canonical source code and three progressively normalized assembly representations, thereby measuring how much of the source-level LLM signal established in prior work persists into compiled machine code. As Table~\ref{tab:related_llm_stylometry} makes clear, a further important difference lies in the experimental regime: human-authorship studies operate with very few samples per author (typically fewer than ten) but large candidate pools (up to several hundred programmers), whereas LLM attribution inverts this setting---thousands of generated samples per model across only a handful of candidate models. Attribution over compiled LLM code therefore occupies a distinct point in this space, combining a small, closed set of authors with abundant per-author data.

 \begin{figure*}[ht]
  \centering
  \includegraphics[width=0.9\textwidth]{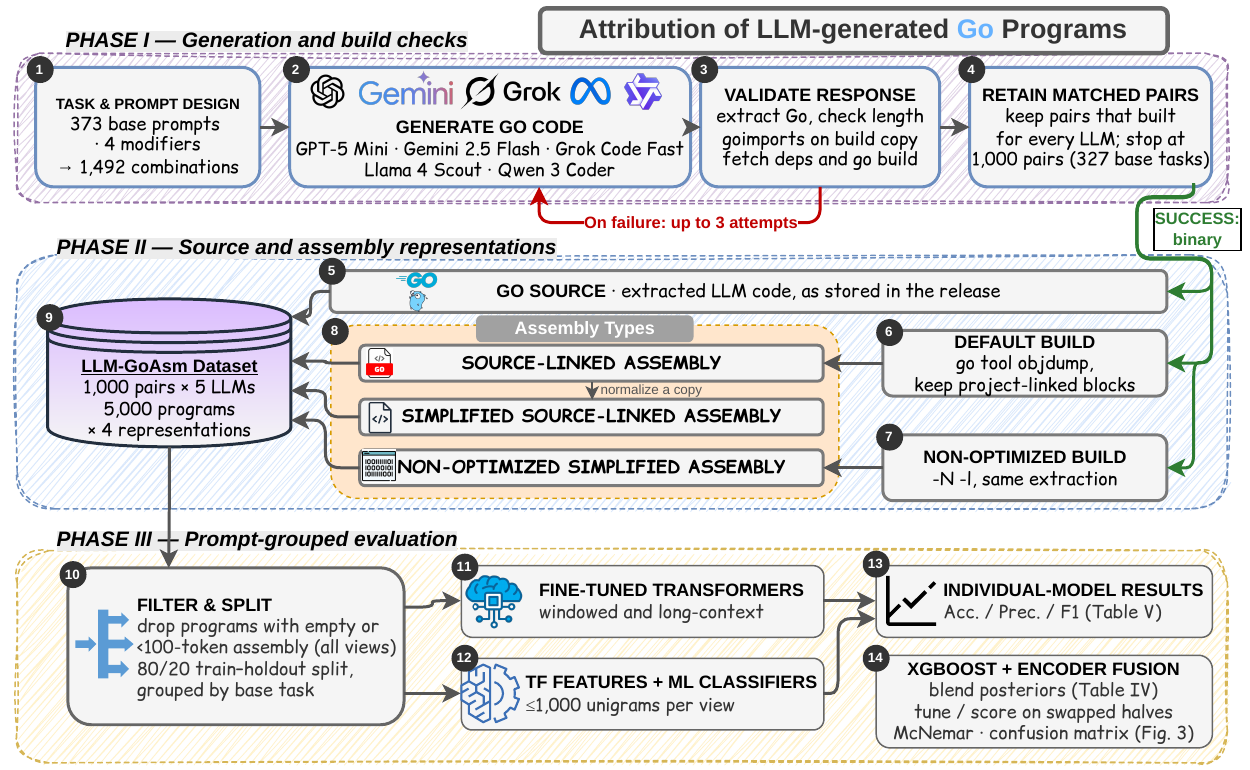}
  \caption{A Fourteen-Step Methodology for LLM Authorship Attribution in Go Source Code and Binaries}
  \label{fig:Framework}
  \end{figure*}

\section{Methodology}
\label{sec:method}
To test whether generator attribution survives compilation, we compared attribution accuracy on Go source code and on three assembly representations of the same programs. Five LLMs received matched tasks and modifiers. We held out entire base tasks for validation so that all versions of a task were either used for training or validation, never both.

\subsection{Prompt Creation}
To cover a diverse range of Go use cases, we manually designed 373 base programming tasks organized into four main application categories: functions, command-line interface (CLI) applications, web servers, and plugins. Table~\ref{tab:categories} presents the distribution of tasks across these categories, along with their descriptions.

One command-line task read, ``Create a CLI app that reads the \texttt{execute.yaml} file in the local folder and assembles and executes the command. The YAML contains parameters such as \texttt{executable}, \texttt{flags}, \texttt{parameters}, \texttt{show\_stdout}, and \texttt{show\_stderr}. If the \texttt{--dry} parameter is provided, just print the command without running it.''

\begin{table}[b]
\centering
\footnotesize
\caption{Base programming tasks by application category.}
\label{tab:categories}
\definecolor{cyanblue}{RGB}{224,238,255}
\setlength{\tabcolsep}{4pt}
\renewcommand{\arraystretch}{1.15}
\setlength{\aboverulesep}{0pt}
\setlength{\belowrulesep}{0pt}
\setlength{\arrayrulewidth}{0.3pt}
\rowcolors{2}{white}{cyanblue!70}
\begin{tabularx}{\columnwidth}{l r|>{\raggedright\arraybackslash}X}
\toprule
\rowcolor{white}
\textbf{Category} & \textbf{Tasks} & \textbf{Requested program} \\
\midrule
Functions & 229 & Functions or types without a \texttt{main} function \\
CLI applications & 92 & A command-line program that handles arguments \\
Web servers & 32 & An HTTP server that takes its port as an argument \\
Plugins & 20 & A Go plugin that extends a host application \\
\specialrule{0.12em}{0pt}{0pt}
\rowcolor{gray!35}\textbf{Total} & \textbf{373} & \\
\bottomrule
\end{tabularx}
\end{table}

A pre-prompt was created for each category to specify requirements such as whether to implement a main function, how to name the package, and the expected code format. We revised each pre-prompt several times to improve the rate of compilable code generation.
To further increase dataset variance, modifiers were introduced. A modifier is an additional instruction that changes how the LLMs write code. Besides the standard ``no modifier'' baseline, we requested a parallelized version using goroutines, a version optimized for CPU and memory usage, or a version with additional error handling. The 373 base tasks and four conditions yielded 1{,}492 possible task--modifier pairs.


\subsection{Model Selection}

We selected five LLMs for the stylometry study, guided by four considerations.
\begin{enumerate}
    \item \textbf{Practical relevance.} We selected models available to developers through a common code-generation API.
    \item \textbf{Coding orientation.} The selection includes dedicated coding models (Grok Code Fast and Qwen 3 Coder) and general-purpose models capable of code generation (GPT-5 Mini, Gemini 2.5 Flash, and Llama 4 Scout).
    \item \textbf{Family diversity.} Each model originates from a different vendor. Prior work has shown that even models within a single family can be distinguished~\cite{bisztrayKnowWhichLLM2026}. Here we selected one representative per family to evaluate attribution across five families.
    \item \textbf{Openness mix.} The selection combines three proprietary and two open-weight models.
\end{enumerate}
All models were queried through OpenRouter.ai with a limit of 5{,}000 output tokens per request. We left the sampling parameters at their defaults. We deliberately excluded dedicated deep-reasoning variants such as OpenAI's o-series and DeepSeek R1. Attribution uses only the emitted code. OpenRouter can route requests to different serving providers, so the attribution labels identify the requested models in Table~\ref{tab:models}.

\subsection{Dataset Generation}

Figure~\ref{fig:Framework} depicts the full pipeline from dataset generation to experimental results. We created a generator script that combined the category pre-prompt and modifier in the system message and supplied the base task as the user message. We checked compilability after each generation as follows.

\begin{enumerate}
    \item Prompted the LLM to generate the code (using the unique task+modifier combo).
    \item Extract the Go code from the response and rejected empty outputs and programs shorter than ten lines.
    \item Write the code to a temporary file, created a \texttt{go.mod} file, and ran \texttt{goimports} on the build copy to format the code and remove unused imports.
    \item Download the required external packages and attempted to compile the program with \texttt{go build}.
\end{enumerate}

After a failed attempt, we requested another generation, up to three attempts in total per model and task--modifier pair in each run. A successful build qualified the program for inclusion. Functional correctness was outside the scope of this study. We saved the extracted source of each accepted program and rebuilt it to produce the assembly representations. All builds used Go 1.25.6 for linux/amd64 on Ubuntu running under the Windows Subsystem for Linux (WSL).

Our collection target was 1{,}000 distinct task--modifier pairs with compilable outputs. During selection, we grouped accepted outputs by task ID and modifier, kept pairs with full generator coverage, and sampled within modifier groups. The retained set comprised 265 default, 265 parallel, 265 optimized, and 205 error-handling pairs spanning 327 base tasks. The public dataset provides outputs from eight generators for these pairs. Our experiments use one accepted program per pair from each of the five models in Table~\ref{tab:models}, yielding 5{,}000 programs before the assembly exclusions. This gives each study model the same task and modifier distribution.
\begin{table}[b]
\centering
\footnotesize
\caption{The tested models and their total parameter counts where publicly reported.}
\label{tab:models}
\definecolor{cyanblue}{RGB}{224,238,255}
\setlength{\tabcolsep}{5.3pt}
\renewcommand{\arraystretch}{1.10}
\setlength{\aboverulesep}{0pt}
\setlength{\belowrulesep}{0pt}
\setlength{\arrayrulewidth}{0.3pt}
\rowcolors{2}{white}{cyanblue!70}
\begin{tabular}{l|l|rc|l}
\toprule
\rowcolor{white}
\textbf{Model} & \textbf{Creator} & \textbf{Size} & \textbf{Open} & \textbf{OpenRouter.ai identifier} \\
\midrule
GPT-5 Mini & OpenAI & N/A & \xmark & \texttt{openai/gpt-5-mini} \\
Gemini 2.5 Flash & Google & N/A & \xmark & \texttt{google/gemini-2.5-flash} \\
Grok Code Fast & xAI & N/A & \xmark & \texttt{x-ai/grok-code-fast-1} \\
Llama 4 Scout & Meta & 109B & \cmark & \texttt{meta-llama/llama-4-scout} \\
Qwen 3 Coder & Qwen & 480B & \cmark & \texttt{qwen/qwen3-coder} \\
\bottomrule
\end{tabular}
\end{table}

\subsection{Assembly Extraction and Representations}
\label{subsec:asm_representations}

To investigate whether stylometric signatures survive the compilation process, we extracted the underlying assembly instructions from the compiled Go binaries using the \texttt{go tool objdump} utility. Since compiled binaries contain a large amount of boilerplate code, we applied a multi-stage heuristic filtering process to isolate the user-attributed (LLM-generated) assembly blocks.

First, we removed all blocks lacking source file path information. Second, we excluded blocks originating from the module cache (\texttt{go/pkg/mod}), as these represent external dependencies rather than the generated logic. Third, we filtered out blocks tied to the Go standard library and the runtime environment using a set of predefined package prefixes. Finally, the remaining blocks were validated based on their directory proximity to the main entry point (\texttt{main.main}) or the plugin origin, retaining only the instructions directly linked to the generated project files. This filtered but otherwise unmodified output still contains raw memory addresses, hexadecimal operands, and absolute file paths, and it constitutes the \textbf{Source-Linked Assembly} representation.
To produce the \textbf{Simplified Source-Linked Assembly} representation, we removed the instruction-address and machine-byte columns and source paths, and replaced recognized jump targets within each block with sequential labels (\texttt{LABEL\_1}, \texttt{LABEL\_2}, \dots). The simplified listings retain source line numbers, function symbols, and operands, including some hexadecimal constants.
A third assembly variant, \textbf{Non-Optimized Simplified Source-Linked Assembly}, applies the same normalization to a separate build with optimizations and inlining disabled (\texttt{go build -gcflags=all="-N -l"}). This lets us compare the two build settings using the same listing format.

\begin{figure*}[t]
    \centering
    \includegraphics[width=0.88\textwidth]{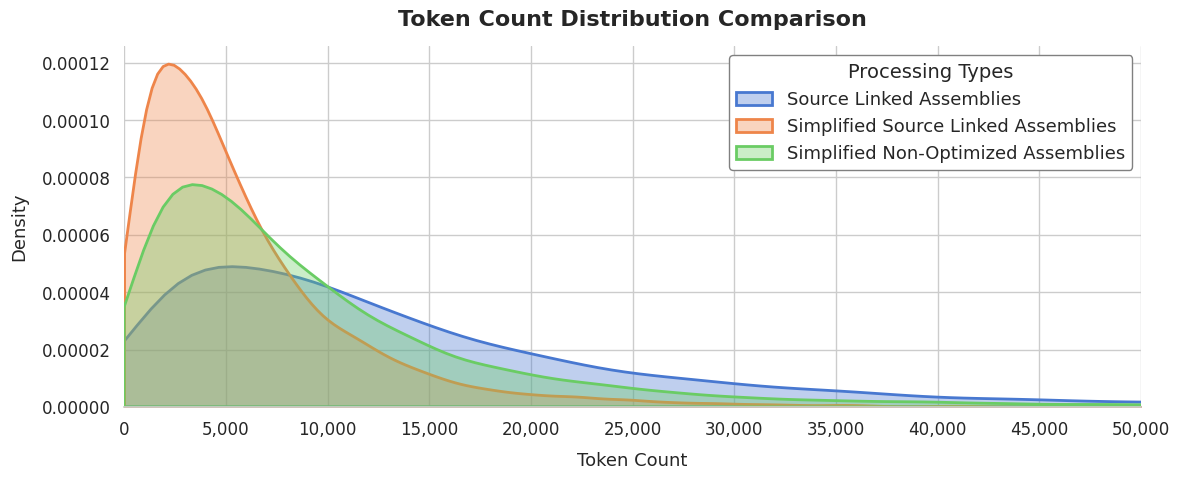}
    \caption{Comparison of token count distributions across different assembly processing stages. The simplification pipeline effectively compresses the sequence lengths, making the inputs viable for token-limited classification models.}
    \label{fig:token_distribution}
\end{figure*}

These three assembly variants are evaluated alongside \textit{Go Source Code}, which consists of the source text extracted from the model responses and serves as the source-level baseline. Figure~\ref{fig:token_distribution} compares token counts across the three assembly representations.

Programs whose simplified source-linked assembly was empty or shorter than 100 tokens under the \texttt{bert-base-cased} tokenizer, including special tokens, were removed from all four representations. This excluded 55 programs, leaving 4{,}945 in each representation.

\subsection{Classification Setup}

We treat attribution as five-class classification: given a Go program or one of its three assembly representations (Section~\ref{subsec:asm_representations}), predict the LLM that generated it.

To avoid leakage, we grouped programs by base task text, so all models and modifiers of a task fall in the same partition. An 80/20 grouped split (\texttt{GroupShuffleSplit}, seed 42) yields 3{,}964 training programs from 261 tasks and 981 validation programs from 66 tasks. Owing to the assembly exclusions, classes are only approximately balanced. We report program-level accuracy and support-weighted precision and F1. For BERT, CodeBERT, Longformer, ModernBERT and Qwen3-4B, validation accuracy also selected the checkpoint; CodeT5 used the final epoch.
Many inputs exceed standard encoder context windows, so we use three strategies (Table~\ref{tab:llm_attribution_go_assembly}):
\begin{itemize}
    \item \textbf{Single window:} the first tokens of each program, up to the model's input limit. With long-context models (ModernBERT, 8{,}192 tokens; Qwen3-4B, 4{,}096 tokens) this covers most programs without chunking.
    \item \textbf{Sliding windows:} overlapping fixed-stride chunks covering the whole program; chunk logits are averaged into one prediction per program.
    \item \textbf{Full program:} unigram frequencies over the entire program, used by the traditional classifiers.
\end{itemize}

\begin{figure}[h]
\centering
\begin{tikzpicture}[
    font=\scriptsize, >={Stealth[length=1.6mm]},
    tok/.style={draw, minimum width=3.4mm, minimum height=3.4mm, inner sep=0pt, fill={rgb,255:red,253;green,205;blue,172}},
    sel/.style={tok, fill={rgb,255:red,179;green,226;blue,205}},
    avg/.style={sel},
    back/.style={draw, rounded corners=1.5pt, fill=black!8, text width=25mm, minimum height=8.5mm, align=center, inner sep=1.5pt, anchor=north},
    head/.style={draw, rounded corners=1.5pt, fill=white, text width=25mm, minimum height=11mm, align=center, inner sep=1.5pt, anchor=north},
    outp/.style={draw, rounded corners=1.5pt, text width=25mm, minimum height=4.6mm, align=center, inner sep=1pt},
    lab/.style={font=\scriptsize\bfseries, align=center},
    note/.style={font=\tiny, text=black!70, align=center},
]
\begin{scope}[xshift=0mm]
  \node[lab] at (0,0) {First token};
  \node[sel,minimum width=6.2mm,font=\tiny\bfseries] (a1) at (-7.1mm,-5mm) {CLS}; \node[tok,right=0.6mm of a1] (a2) {};
  \node[tok,right=0.6mm of a2] (a3) {}; \node[right=0mm of a3] (a4) {\tiny$\cdots$};
  \node[tok,right=0mm of a4] (a5) {};
  \node[back] (b1) at (0,-10mm) {BERT, CodeBERT,\\Longformer};
  \draw[->] (0,-6.9mm) -- (b1.north);
  \node[head] (h1) at (0,-21.5mm) {standard head};
  \draw[->] (b1.south) -- (h1.north);
  \node[outp,anchor=north] (o1) at (0,-36mm) {5 classes}; \draw[->] (h1) -- (o1);
  \node[note,below=0.5mm of o1] {full fine-tuning};
\end{scope}
\begin{scope}[xshift=28mm]
  \node[lab] at (0,0) {Mean of all tokens};
  \node[avg] (c1) at (-8.5mm,-5mm) {}; \node[avg,right=0.6mm of c1] (c2) {};
  \node[avg,right=0.6mm of c2] (c3) {}; \node[right=0mm of c3] (c4) {\tiny$\cdots$};
  \node[avg,right=0mm of c4] (c5) {};
  \node[back] (b2) at (0,-10mm) {ModernBERT,\\CodeT5};
  \draw[->] (0,-6.9mm) -- (b2.north);
  \node[head] (h2) at (0,-21.5mm) {standard head\\(JSA-style for CodeT5)};
  \draw[->] (b2.south) -- (h2.north);
  \node[outp,anchor=north] (o2) at (0,-36mm) {5 classes}; \draw[->] (h2) -- (o2);
  \node[note,below=0.5mm of o2] {LoRA (ModernBERT)\\full fine-tuning (CodeT5)};
\end{scope}
\begin{scope}[xshift=56mm]
  \node[lab] at (0,0) {Last token};
  \node[tok] (d1) at (-8.5mm,-5mm) {}; \node[tok,right=0.6mm of d1] (d2) {};
  \node[tok,right=0.6mm of d2] (d3) {}; \node[right=0mm of d3] (d4) {\tiny$\cdots$};
  \node[sel,right=0mm of d4] (d5) {};
  \node[back] (b3) at (0,-10mm) {Qwen3-4B\\(decoder-only)};
  \draw[->] (0,-6.9mm) -- (b3.north);
  \node[head] (h3) at (0,-21.5mm) {linear layer\\(replaces LM head)};
  \draw[->] (b3.south) -- (h3.north);
  \node[outp,anchor=north] (o3) at (0,-36mm) {5 classes}; \draw[->] (h3) -- (o3);
  \node[note,below=0.5mm of o3] {LoRA};
\end{scope}
\end{tikzpicture}
\caption{Classification heads of the transformer models, grouped by which token outputs the head reads. Green tokens feed the head, orange tokens are not used. Each head outputs a probability for each of the five LLMs.}
\label{fig:heads}
\end{figure}
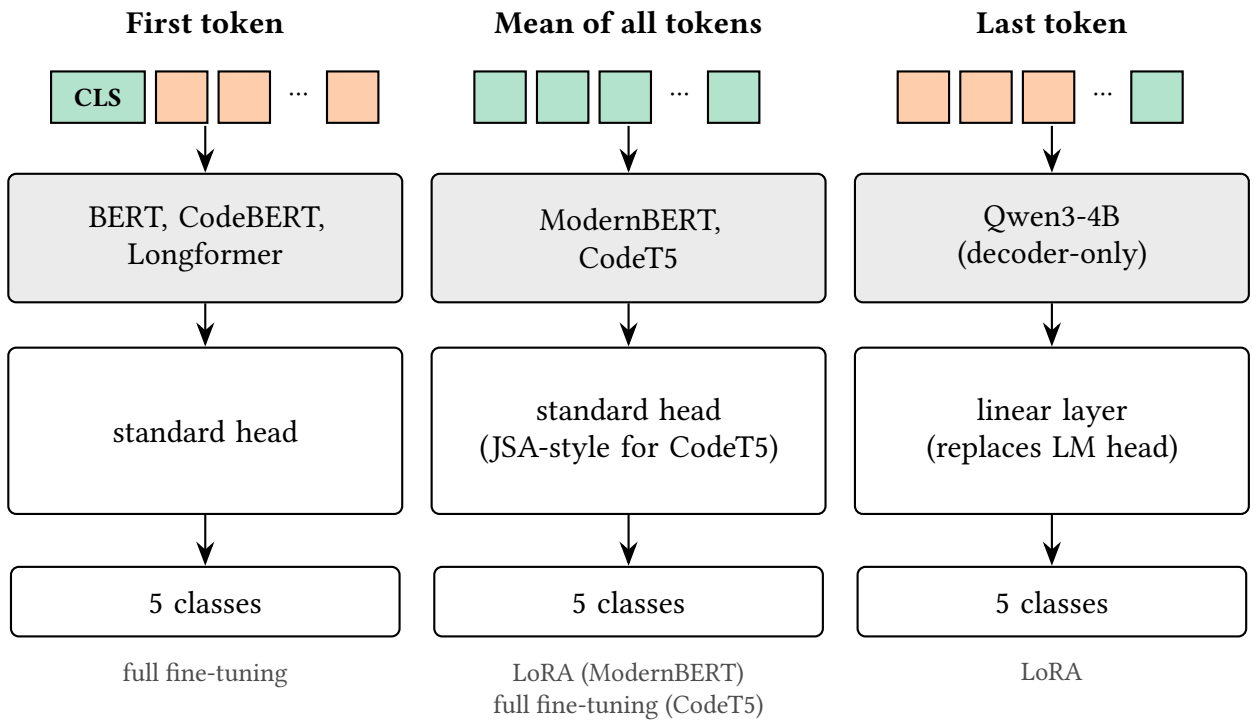

Each transformer's token-prediction layer is replaced by a five-class head (Fig.~\ref{fig:heads}). BERT, CodeBERT and Longformer use the standard Hugging Face heads on the [CLS] token~\cite{devlinBERTPretrainingDeep2019,beltagyLongformerLongDocumentTransformer2020}. ModernBERT and CodeT5 mean-pool all token outputs (the default for ModernBERT). Qwen3-4B, a decoder, uses the last token, the only position that attends to the whole input. For CodeT5 we use the CodeT5+ (770M) encoder with the CodeT5-Authorship head~\cite{bisztrayKnowWhichLLM2026,tihanyiHiddenDNALLMGenerated2026}: dropout ($p=0.2$), a 768-unit tanh layer, dropout, and a linear output layer, fed with mean-pooled rather than first-token outputs.

ModernBERT and Qwen3-4B were trained with LoRA ($r=16$, $\alpha=32$) and fully trained heads. All other models were fully fine-tuned.

\section{Experimental Results}
\label{sec:experimental_results}

We report the 5-class attribution results for all four representations in Table~\ref{tab:llm_attribution_go_assembly}. The baseline for all experiments is approximately 20\% accuracy, which corresponds to random guessing over the five candidate models. We structure the discussion around two central questions: how much stylometric signal is present in the canonical Go source code, and how much of that signal survives the compilation process across the different assembly representations.

\subsection{Attribution from Go Source Code}

The two highest reported source-code accuracies are 88.99\% for ModernBERT and 90.21\% for Longformer (see all results in   Table~\ref{tab:llm_attribution_go_assembly}). The CodeT5+ encoder with a classification head reaches 88.58\%, CodeBERT 80.63\%, and BERT 75.64\%. Among the conventional classifiers, XGBoost leads at 77.27\%, while KNN reaches 49.44\%. CodeT5+ with a 512-token input limit exceeds XGBoost by 11.31 percentage points. CodeT5+ also outperforms BERT and CodeBERT at the same input limit. The models differ in architecture and pre-training, so their ranking alone cannot isolate the effect of context length, but empirically long-context models have the best performance at least on source code.

\subsection{Attribution from Assembly Representations}

Across all three assembly variants, accuracy drops substantially relative to source code, settling in the 50--60\% range for the strongest models. Although far below the source-code upper bound, this remains well above the random baseline, which we read as a preliminary indication that author-discriminative signal partially survives compilation rather than being erased by it. This is consistent with prior observations that stylistic traces can persist into compiled artifacts~\cite{rosenblumWhoWroteThis2011, caliskanWhenCodingStyle2018}.

\textbf{Source-Linked Assembly.} On the raw, source-linked assembly, conventional classifiers match or even outperform the transformer encoders. XGBoost achieves 58.8\%, while the best transformer result is around 51.7\%, reached by both BERT and CodeBERT. A likely explanation lies in the nature of the noise present in this representation: raw memory addresses and hexadecimal constants are highly variable across samples and carry no authorship signal, yet they occupy a large share of the token budget. For transformer encoders, this is particularly harmful because attention is distributed across all tokens in a window, meaning that the model must learn to suppress a large volume of sample-specific noise before it can focus on the opcode and operand patterns that actually differ between authors. Conventional classifiers are less affected: unigram frequency statistics naturally ignore tokens that vary arbitrarily across samples, since such tokens contribute little to the class-discriminative directions in feature space. Training time also favors the classical approach: each encoder required well over an hour under the sliding window setup, while XGBoost finished in under a minute.

\textbf{Simplified Source-Linked Assembly.} Normalizing the assembly by removing raw addresses, hexadecimal constants, and file paths, and relabeling jump targets yields a modest but consistent improvement for the transformer encoders. CodeT5 rises from 51.27\% to 59.23\%, CodeBERT from 51.68\% to 59.43\%, and BERT from 51.68\% to 54.23\%, and the best overall result on this representation (CodeBERT, 59.43\%) slightly exceeds the best raw-assembly result. Two factors likely contribute to this improvement. First, the normalization directly removes the noise identified as harmful in the previous section, allowing the model to allocate its attention budget toward opcode and operand patterns rather than sample-specific address literals. Second, the shorter sequences produced by simplification (Figure~\ref{fig:token_distribution}) mean that a larger fraction of the actual instruction content fits within each window, compounding the benefit of the cleaner input. Notably, the long-context models that process the input without chunking (ModernBERT at 8{,}192 tokens, 56.98\%; Qwen3-4B at 4{,}096 tokens, 56.27\%) do not surpass the best chunked short-context configurations, despite far higher training cost (Qwen3-4B required roughly twelve hours). This suggests that the gains from simplification stem primarily from noise removal and better instruction coverage per window, rather than from increased context length alone.

\textbf{Non-Optimized Simplified Source-Linked Assembly.} Disabling inlining and optimization (\texttt{-N -l}) is intended to keep the compiled structure closer to the original source, and therefore potentially more attributable. In practice, the best result (XGBoost, 60.96\%) is only about three points above its optimized simplified counterpart (XGBoost, 58.00\%). This small margin suggests two possible interpretations: either the default compiler optimizations erase only a limited amount of author-specific signal to begin with, leaving little room for improvement, or the structural benefit of disabling optimizations is partly cancelled out by the longer sequences it produces, which makes the classification task harder.

\textbf{The role of the sliding window.} The clearest effect across the assembly experiments is the importance of covering the whole sample. For BERT on the simplified representation, accuracy increases from 43.73\% (truncated) to 54.23\% (sliding window); on the non-optimized variant the gap is similar (44.34\% to 55.05\%, with the truncated F1 collapsing to 33.12, pointing to a near-degenerate prediction distribution). This contrasts with the source-code setting reported in related work, where the leading cues tended to reside in the first tokens, and it suggests that in assembly the discriminative information is spread more evenly across the sequence.

\begin{table}[t]
\centering
\footnotesize
\caption{Five-class validation accuracy (\%) for XGBoost and encoder fusion. Bold marks the highest fusion accuracy within each representation.}
\label{tab:fusion}
\definecolor{cyanblue}{RGB}{224,238,255}
\setlength{\tabcolsep}{5.8pt}
\renewcommand{\arraystretch}{1.10}
\setlength{\aboverulesep}{0pt}
\setlength{\belowrulesep}{0pt}
\setlength{\arrayrulewidth}{0.3pt}
\rowcolors{2}{white}{cyanblue!70}
\begin{tabular}{l|rr|r|rrrr}
\toprule
\rowcolor{white}
\textbf{Encoder} & \textbf{TF} & \textbf{Enc.} & $\widetilde{w}$ & \textbf{Fused} & $\Delta$ & $p$ & $\bar{\Delta}_{25}$ \\
\midrule
\rowcolor{gray!35}\multicolumn{8}{c}{\strut\bfseries\MakeUppercase{Go source code}} \\
BERT & 77.27 & 75.64 & 0.50 & 82.16 & $+4.89$ & $<0.001$ & $+4.44$ \\
CodeBERT & 77.27 & 80.63 & 0.45 & 84.20 & $+3.57$ & $<0.001$ & $+3.60$ \\
CodeT5 & 77.27 & 88.58 & 0.45 & \textbf{90.11} & $+1.53$ & 0.008 & $+1.21$ \\
\specialrule{0.12em}{0pt}{0pt}
\rowcolor{gray!35}\multicolumn{8}{c}{\strut\bfseries\MakeUppercase{Simplified source-linked assembly}} \\
BERT & 58.00 & 54.23 & 0.35 & 61.26 & $+3.26$ & 0.007 & $+2.41$ \\
CodeBERT & 58.00 & 59.43 & 0.30 & 62.69 & $+3.26$ & 0.014 & $+2.81$ \\
CodeT5 & 58.00 & 59.23 & 0.35 & \textbf{64.32} & $+5.10$ & $<0.001$ & $+4.60$ \\
\specialrule{0.12em}{0pt}{0pt}
\rowcolor{gray!35}\multicolumn{8}{c}{\strut\bfseries\MakeUppercase{Non-optimized simplified source-linked assembly}} \\
BERT & 60.96 & 55.05 & 0.40 & 63.61 & $+2.65$ & 0.019 & $+2.27$ \\
CodeBERT & 60.96 & 59.94 & 0.20 & 63.20 & $+2.24$ & 0.037 & $+2.36$ \\
CodeT5 & 60.96 & 58.92 & 0.25 & \textbf{64.12} & $+3.16$ & 0.010 & $+2.36$ \\
\bottomrule
\end{tabular}
\par\smallskip
\parbox{\columnwidth}{\raggedright\footnotesize
TF denotes XGBoost on unigram term frequencies without IDF weighting. Enc. denotes the encoder. Fusion averages their class probabilities with weights $w$ and $1-w$. Accuracy pools 981 programs over two task-disjoint folds (seed 42). Each fold uses the weight selected on the other fold (grid step 0.05).
$\widetilde{w}$ is the median first-half weight across 25 partitions.
$\Delta$ is the gain over the stronger component in percentage points, and $\bar{\Delta}_{25}$ is its mean across those partitions.
$p$ is the nominal two-sided exact McNemar $p$-value for the paired program predictions.}
\end{table}

\subsection{Hybrid Lexical--Contextual Fusion}
\label{subsec:fusion}

On assembly, the XGBoost term-frequency classifier and the fine-tuned encoders reach similar accuracy but make mistakes on different documents: on 27--34\% of the assembly validation documents, exactly one of the two classifiers identifies the correct author, and in roughly half of these cases it is the term-frequency classifier, in the other half the encoder. Combining the two could therefore correct some of each one's errors. We combine the probabilities that they assign to each of the five candidate authors by weighted soft voting~\cite{kittlerCombiningClassifiers1998}, $P_{\mathrm{fused}} = w \cdot P_{\mathrm{TF}} + (1-w) \cdot P_{\mathrm{enc}}$, and predict the author with the highest fused probability. With $w = 1$ only the term-frequency classifier counts, and with $w = 0$ only the encoder. We split the validation set into two halves that share no prompts. We choose $w$ by grid search on one half and use it to predict the other half, then swap the two halves. In this way, every validation document is predicted with a weight that was chosen without it, and all accuracies are measured on the full validation set.

For example, consider a simplified assembly document written by Llama 4 Scout, with CodeT5 as the encoder. CodeT5 wrongly prefers Qwen 3 Coder, assigning it 0.58 and the true author only 0.28, while the term-frequency classifier assigns 0.95 to Llama 4 Scout and 0.04 to Qwen 3 Coder. With the selected $w = 0.35$, Llama 4 Scout gets $0.35 \cdot 0.95 + 0.65 \cdot 0.28 = 0.51$ and Qwen 3 Coder gets $0.35 \cdot 0.04 + 0.65 \cdot 0.58 = 0.39$, so the fused prediction is correct. Fusion can also turn a correct CodeT5 prediction into a wrong one, but less often: in this setting, it corrects 107 of CodeT5's errors and introduces 57 new ones.

Table~\ref{tab:fusion} shows that fusion is at least as accurate as the stronger of its two classifiers in all nine settings. To test whether a gain is more than chance, we use McNemar's test~\cite{mcnemarNoteSamplingError1947,dietterichApproximateStatisticalTests1998}, the standard test for comparing two classifiers on the same examples. It considers only the documents on which the two disagree, such as the 107 corrected and 57 broken documents above, and asks whether the split between them is too uneven to be a coin flip; for these, $p < 0.001$. In Table~\ref{tab:fusion}, each fusion result is tested against the stronger of its two classifiers. The gain is significant ($p < 0.05$) in all nine settings. With the best encoder (CodeBERT), fusion raises accuracy from 59.43\% to 62.69\% on simplified assembly, and on non-optimized assembly from 60.96\% (the term-frequency classifier alone) to 63.20\%.

Fusion helps most when the two classifiers are similarly accurate. When one is far ahead, there is less to gain. As a control, combining two encoders or two term-frequency classifiers in the same way gains much less on assembly (under one point on average). This suggests that the benefit comes mainly from pairing a lexical and a contextual classifier, which make different mistakes, rather than from ensembling as such.

\begin{figure}[h]
\centering
\includegraphics[width=\columnwidth]{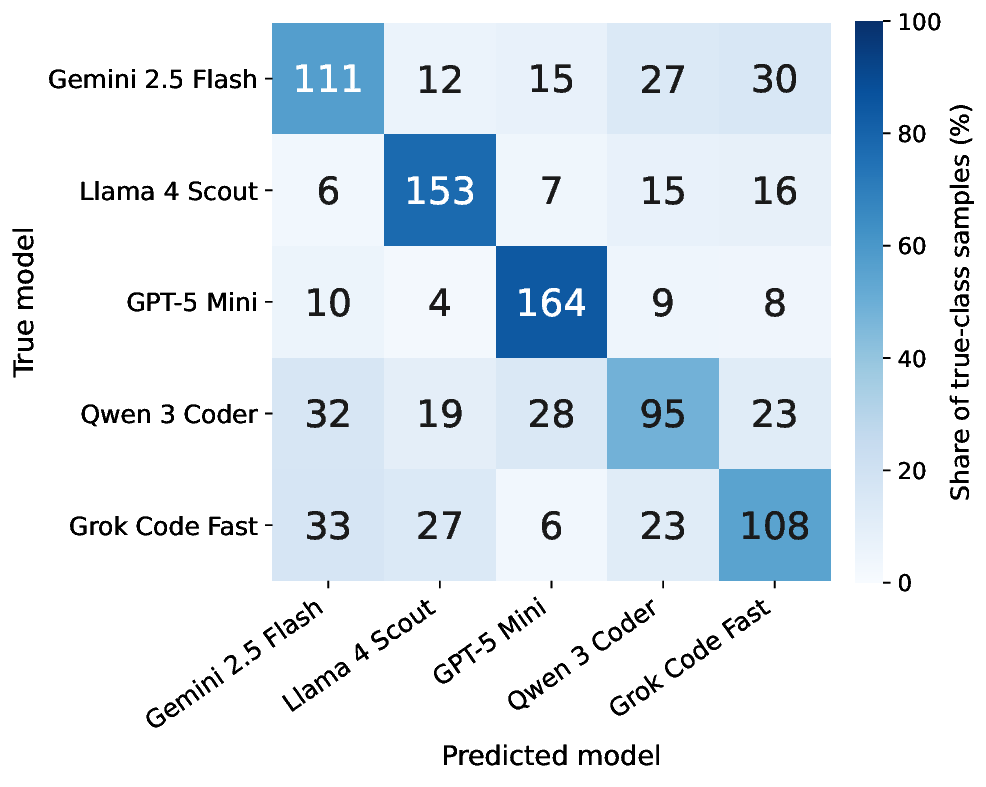}
\caption{On simplified source-linked assembly: confusion matrix of the best hybrid model, CodeT5 fused with the XGBoost term-frequency classifier on simplified assembly (64.32\%, Table~\ref{tab:fusion}), on the 981 validation samples. Each half of the prompt-disjoint split is predicted with the fusion weight chosen on the other half.}
\label{fig:confusion}
\end{figure}

\subsection{Per-Model Fusion Confusion}

On simplified source-linked assembly, the fused CodeT5 and XGBoost classifier identified GPT-5 Mini most reliably (84\% recall), followed by Llama 4 Scout (78\%; Fig.~\ref{fig:confusion}). Recall was lower for Gemini 2.5 Flash (57\%), Grok Code Fast (55\%), and Qwen 3 Coder (48\%). GPT-5 Mini's errors were spread across all four alternative labels.

A recurring error was predicting Gemini for programs generated by Grok or Qwen. About one in six programs from each model received the Gemini label (33 Grok programs and 32 Qwen programs). Confusion also ran in the other direction, with 30 Gemini programs attributed to Grok and 27 to Qwen. Qwen programs were also attributed to GPT-5 Mini in 28 cases, nearly as often as they were attributed to Gemini.

Fusion improved recall for Gemini, Grok, and Qwen by about seven percentage points each over CodeT5 alone. GPT-5 Mini gained little from fusion because CodeT5 already identified it reliably. Even with fusion, Qwen 3 Coder was the only generator whose programs were misclassified more often than they were correctly attributed.

\begin{table*}[t]
\centering
\footnotesize
\caption{Five-class generator attribution on 981 validation programs. Accuracy, support-weighted precision, and support-weighted F1 are percentages. Bold marks the best single-model accuracy per variant. Training time is given in h:mm:ss.}
\label{tab:llm_attribution_go_assembly}
\definecolor{cyanblue}{RGB}{224,238,255}
\setlength{\tabcolsep}{8pt}
\renewcommand{\arraystretch}{1.10}
\setlength{\aboverulesep}{0pt}
\setlength{\belowrulesep}{0pt}
\setlength{\arrayrulewidth}{0.3pt}
\rowcolors{2}{white}{cyanblue!70}
\begin{tabularx}{\textwidth}{l|c|rc|rrrr|>{\raggedright\arraybackslash}X}
\toprule
\rowcolor{white}
\textbf{Model} & \textbf{Family} & \textbf{Max. tokens} & \textbf{Input} & \textbf{Acc.} & \textbf{Prec.} & \textbf{F1} & \textbf{Time} & \textbf{Run settings} \\
\midrule
\rowcolor{gray!35}\multicolumn{9}{c}{\strut\bfseries\MakeUppercase{Go source code}} \\
BERT & Encoder & 512 & Single & 75.64 & 77.23 & 75.79 & 0:06:28 & 12 layers \\
CodeBERT & Encoder & 512 & Single & 80.63 & 82.86 & 80.67 & 0:05:15 & 12 layers, SDPA \\
CodeT5 & Encoder & 512 & Single & 88.58 & 88.85 & 88.60 & 0:14:39 & 24 layers, dropout 0.2 \\
Longformer & Encoder & 4{,}096 & Single & \textbf{90.21} & 90.33 & 90.18 & 1:00:18 & 12 layers, attention window 512 \\
ModernBERT & Encoder & 8{,}192 & Single & 88.99 & 88.92 & 88.91 & 0:24:11 & 22 layers, LoRA, FA2 \\
\hline
XGBoost & ML & -- & Full & 77.27 & 77.71 & 77.33 & 0:00:22 & 400 estimators \\
Random Forest & ML & -- & Full & 72.99 & 72.77 & 72.51 & 0:00:06 & 400 trees \\
Linear SVM & ML & -- & Full & 74.52 & 74.32 & 74.15 & 0:00:02 & 2,000 max. iterations \\
Logistic Regression & ML & -- & Full & 69.32 & 69.54 & 68.95 & 0:00:09 & 2,000 max. iterations \\
KNN & ML & -- & Full & 49.44 & 48.88 & 47.38 & 0:00:02 & 5 neighbors \\
\specialrule{0.12em}{0pt}{0pt}
\rowcolor{gray!35}\multicolumn{9}{c}{\strut\bfseries\MakeUppercase{Source-linked assembly}} \\
BERT & Encoder & 512 & Sliding & 51.68 & 50.66 & 50.73 & 1:27:34 & 12 layers, overlap 128 \\
CodeBERT & Encoder & 512 & Sliding & 51.68 & 50.81 & 50.61 & 1:55:37 & 12 layers, SDPA, overlap 128 \\
CodeT5 & Encoder & 512 & Sliding & 51.27 & 49.81 & 49.67 & 1:36:00 & 24 layers, dropout 0.2, overlap 128, 8 epochs \\
Longformer & Encoder & 4{,}096 & Sliding & 43.53 & 42.34 & 42.28 & 1:37:01 & 12 layers, attention window 512 \\
\hline

XGBoost & ML & -- & Full & \textbf{58.82} & 58.22 & 58.40 & 0:00:50 & 400 estimators \\
Random Forest & ML & -- & Full & 54.13 & 53.10 & 53.00 & 0:00:16 & 400 trees \\
Linear SVM & ML & -- & Full & 46.69 & 44.40 & 43.79 & 0:00:08 & 2,000 max. iterations \\
Logistic Regression & ML & -- & Full & 42.41 & 40.23 & 39.10 & 0:00:15 & 2,000 max. iterations \\
KNN & ML & -- & Full & 36.80 & 37.84 & 33.46 & 0:00:09 & 5 neighbors \\
\specialrule{0.12em}{0pt}{0pt}
\rowcolor{gray!35}\multicolumn{9}{c}{\strut\bfseries\MakeUppercase{Simplified source-linked assembly}} \\
BERT & Encoder & 512 & Single & 43.73 & 43.33 & 43.38 & 0:03:46 & 12 layers \\
BERT & Encoder & 512 & Sliding & 54.23 & 53.40 & 53.51 & 0:39:44 & 12 layers, overlap 128 \\

CodeBERT & Encoder & 512 & Sliding & \textbf{59.43} & 60.76 & 58.94 & 0:44:51 & 12 layers, SDPA, overlap 128 \\
CodeT5 & Encoder & 512 & Sliding & 59.23 & 58.84 & 58.72 & 1:56:31 & 24 layers, dropout 0.2, overlap 128 \\
Longformer & Encoder & 4{,}096 & Sliding & 48.01 & 48.60 & 48.05 & 1:28:31 & 12 layers, attention window 512 \\
ModernBERT & Encoder & 8{,}192 & Single & 56.98 & 56.51 & 56.46 & 1:15:38 & 22 layers, LoRA, FA2 \\
ModernBERT & Encoder & 8{,}192 & Sliding & 56.27 & 57.03 & 56.47 & 1:41:12 & 22 layers, LoRA, FA2 \\
Qwen3-4B & Decoder & 512 & Single & 42.20 & 40.65 & 41.22 & 1:00:00 & 36 layers, LoRA, FA2, GC, 7 epochs \\
Qwen3-4B & Decoder & 4{,}096 & Single & 56.27 & 56.79 & 56.44 & 11:57:09 & 36 layers, LoRA, FA2, GC \\
\hline
XGBoost & ML & -- & Full & 58.00 & 57.70 & 57.76 & 0:00:33 & 400 estimators \\
Random Forest & ML & -- & Full & 54.84 & 53.83 & 53.56 & 0:00:09 & 400 trees \\
Linear SVM & ML & -- & Full & 47.50 & 44.96 & 45.00 & 0:00:03 & 2,000 max. iterations \\
Logistic Regression & ML & -- & Full & 45.57 & 43.78 & 42.97 & 0:00:11 & 2,000 max. iterations \\
KNN & ML & -- & Full & 34.25 & 33.89 & 31.90 & 0:00:03 & 5 neighbors \\
\specialrule{0.12em}{0pt}{0pt}
\rowcolor{gray!35}\multicolumn{9}{c}{\strut\bfseries\MakeUppercase{Non-optimized simplified source-linked assembly}} \\
BERT & Encoder & 512 & Single & 44.34 & 45.38 & 33.12 & 0:03:26 & 12 layers \\
BERT & Encoder & 512 & Sliding & 55.05 & 54.32 & 54.03 & 1:15:19 & 12 layers, overlap 128 \\
CodeBERT & Encoder & 512 & Sliding & 59.94 & 59.82 & 59.73 & 0:56:13 & 12 layers, SDPA, overlap 128 \\
CodeT5 & Encoder & 512 & Sliding & 58.92 & 58.14 & 58.37 & 2:45:33 & 24 layers, dropout 0.2, overlap 128 \\
\hline

XGBoost & ML & -- & Full & \textbf{60.96} & 60.41 & 60.51 & 0:00:38 & 400 estimators \\
Random Forest & ML & -- & Full & 53.11 & 51.10 & 51.01 & 0:00:11 & 400 trees \\
Linear SVM & ML & -- & Full & 48.32 & 46.31 & 44.99 & 0:00:04 & 2,000 max. iterations \\
Logistic Regression & ML & -- & Full & 43.12 & 40.32 & 38.50 & 0:00:11 & 2,000 max. iterations \\
KNN & ML & -- & Full & 36.49 & 35.61 & 34.26 & 0:00:04 & 5 neighbors \\
\bottomrule
\end{tabularx}
\end{table*}

\section{Discussion}
\label{sec:discuss}

\subsection{What Survives Compilation}

Our results answer RQ1 positively for both Go source code and source-linked disassembly, with higher accuracy on source code. Longformer correctly attributes 90.21\% of source programs on tasks held out from training. The classifier sees the source text extracted from each model response, while \texttt{goimports} formats the temporary copy used for compilation. Formatting could therefore contribute to source attribution alongside choices such as naming, function decomposition, package use, and error handling. The source experiment leaves their relative contributions open.

For RQ2, compilation removes a little under half of this signal. Measured as the margin above the 20\% chance level, the best single assembly classifier (60.96\%) keeps about 58\% of the margin reached on source code (90.21\%). Three observations indicate what kind of signal remains. First, XGBoost on instruction unigrams matches or beats every fine-tuned encoder on two of the three assembly variants and trails the best encoder by under 1.5 points on the third, whereas on source code it trails the best encoder by about 13 points. Much of what remains is which instructions, calls, and runtime routines appear and how often, rather than an ordering that only a sequence model can read. Second, encoders gain most from seeing the whole sample (43.73\% to 54.23\% for BERT on simplified assembly), so the evidence is spread across the binary rather than concentrated at its start, as expected if every compiled function contributes a little. Third, disabling optimization and inlining adds only about three points (58.00\% to 60.96\%). The default Go compiler erases less author-specific structure than one might expect, and binaries built with default settings are nearly as attributable as debug builds.

\subsection{Combining Lexical and Contextual Classifiers}

Our fusion experiments (Section~\ref{subsec:fusion}) suggest that the two classifier families capture partly different evidence. Blending their class probabilities is significantly better than the stronger component in all nine settings. The gain does not shrink with compilation: the significant assembly gains appear on both variants, where the encoders and the term-frequency classifier are within a few points of each other and appear to make different enough errors for blending to help. On source code, CodeT5 is about eleven points ahead of the lexical classifier, leaving less to add. We would not treat this pattern as settled from nine measurements, but it suggests that on compiled code the two families are better used together than chosen between: fusion reaches 64.32\%, 5.1 points above the stronger component on the same held-out documents, without any further training.

\subsection{Practical Implications}

At roughly 60\% over five candidates, assembly-level attribution is not reliable enough to name the generator of a single binary with confidence, and we do not suggest using it that way. It is, however, far from uninformative. A ranked list of likely generators can narrow an investigation, for example when tracing a vulnerable code pattern back to the assistant that tends to produce it, or when assessing whether a third-party component in the software supply chain was largely machine-generated. Where several binaries or many functions are believed to share an origin, per-sample predictions could be aggregated; we expect this to raise confidence but have not tested it. The result also has a privacy side: developers who ship compiled Go code may assume that compilation hides how it was written, yet the binary reveals, well above chance, which assistant produced it. Finally, the per-model confusion on simplified assembly (Fig.~\ref{fig:confusion}) shows that attributability is uneven. GPT-5 Mini and Llama 4 Scout are recognized in roughly four of five cases, whereas Gemini 2.5 Flash, Qwen 3 Coder, and Grok Code Fast are often mistaken for one another, so the reliability of an attribution depends on which models are among the candidates.

\subsection{Limitations}
\label{sec:limitations}

\textbf{Candidate generators:} The classifier assigns each program to one of five requested models, each from a different family. We did not evaluate rejection of unseen generators, attribution among versions of the same family, or attribution of human-written, human-edited, or mixed-generator code.

\textbf{Collection through OpenRouter:} We collected all programs within a short time window using the same task prompts and generation script for all five models. We left provider routing unrestricted and evaluated attribution to the requested model. We did not compare attribution accuracy across serving providers.

\textbf{Task selection:} We retained task--modifier pairs with compilable outputs across generators, allowing up to three attempts per model and pair in each generation run. This gave the five study models matched tasks before assembly-length filtering. The corpus favors tasks that yielded buildable single-file programs, and 730 of the 1{,}000 retained pairs are function tasks. We did not test functional correctness of the codes.

\textbf{Evaluation:} We used a single 80/20 split by base task, with 981 programs from 66 tasks in the common validation set. Several classifiers also used this set for checkpoint selection, so their reported accuracies may be optimistic. We did not test pairwise differences between individual classifiers. Small gaps in validation accuracy therefore do not establish that one classifier will perform better on new tasks. The reported McNemar tests compare each fusion with its stronger component and pair predictions by program, without accounting for dependence among programs from the same task.

\subsection{Future Work}
Three directions follow from this study. \emph{Robustness:} evaluate frozen models on new tasks with task-level resampling, and test transfer across Go versions, architectures, and stripped or obfuscated executables. \emph{Cue ablation:} compare full listings with instruction-only, metadata-only, and symbol-free listings. \emph{Open-world attribution:} measure cross-provider transfer for the same model, detect unseen generators, separate closely related model versions, and attribute mixed-author projects at the function level.

\section{Conclusion}
\label{sec:conc}

Using LLM-GoAsm, we followed the same Go programs from source code to disassembly to measure how compilation affects generator attribution. Here, we answer our original research questions:

\textbf{RQ1. Can we identify the generator from Go source code and compiled code?}
Yes. On Go source code from tasks held out of training, Longformer identified the generator with 90.21\% accuracy, CodeT5 with 88.58\%, and XGBoost with 77.27\%. Earlier studies reached about 95\% on C with five LLMs and 88.50\% on JavaScript with twenty~\cite{bisztrayKnowWhichLLM2026,tihanyiHiddenDNALLMGenerated2026}, so Go source carries a comparably strong signal, although the studies differ in tasks and candidate models.

Compilation made attribution substantially harder. Given simplified source-linked assembly of the same programs, CodeT5 fell to 59.23\%. Combining its predictions with those of XGBoost raised accuracy to 64.32\%. Even after compilation, the generator was identified for nearly two in three programs, against one in five expected by chance.

\textbf{RQ2. How much attribution signal survives compilation, and which representations preserve it best?}
Source code preserves the most signal. On assembly, the best single classifiers reached 58.82\% on raw source-linked listings, 59.43\% on simplified listings, and 60.96\% on simplified listings with optimization and inlining disabled. The effect of simplification depended on the classifier: CodeT5 benefited from it, while XGBoost scored slightly higher on raw listings. XGBoost gave the best single-model assembly result on the non-optimized build, but the strongest result overall came from fusing the two classifiers on optimized, simplified assembly.
Model fingerprints are therefore attenuated, not erased, by compilation.

\bibliographystyle{ACM-Reference-Format}
\bibliography{references}

@article{kittlerCombiningClassifiers1998,
	title = {On {Combining} {Classifiers}},
	volume = {20},
	issn = {0162-8828},
	url = {https://doi.org/10.1109/34.667881},
	doi = {10.1109/34.667881},
	number = {3},
	urldate = {2026-12-14},
	journal = {IEEE Transactions on Pattern Analysis and Machine Intelligence},
	author = {Kittler, Josef and Hatef, Mohamad and Duin, Robert P. W. and Matas, Jiri},
	month = mar,
	year = {1998},
	pages = {226--239},
}

@article{mcnemarNoteSamplingError1947,
	title = {Note on the sampling error of the difference between correlated proportions or percentages},
	volume = {12},
	issn = {1860-0980},
	url = {https://doi.org/10.1007/BF02295996},
	doi = {10.1007/BF02295996},
	language = {en},
	number = {2},
	urldate = {2026-12-14},
	journal = {Psychometrika},
	author = {McNemar, Quinn},
	month = jun,
	year = {1947},
	pages = {153--157},
}

@article{dietterichApproximateStatisticalTests1998,
	title = {Approximate statistical tests for comparing supervised classification learning algorithms},
	volume = {10},
	issn = {0899-7667},
	url = {https://doi.org/10.1162/089976698300017197},
	doi = {10.1162/089976698300017197},
	number = {7},
	urldate = {2026-12-14},
	journal = {Neural Computation},
	author = {Dietterich, Thomas G.},
	month = oct,
	year = {1998},
	pages = {1895--1923},
}

@article{aliDoesCodingStyle2025,
	title = {Does {Coding} {Style} {Really} {Survive} {Compilation}? {Stylometry} of {Executable} {Code} {Revisited}},
	issn = {2299-0984},
	shorttitle = {Does {Coding} {Style} {Really} {Survive} {Compilation}?},
	url = {https://petsymposium.org/popets/2025/popets-2025-0102.php},
	urldate = {2026-12-11},
	journal = {Proceedings on Privacy Enhancing Technologies},
	author = {Ali, Muaz and Bilgis, Tugay and Bozdag, Nimet Beyza and Debray, Saumya and Rahaman, Sazzadur},
	year = {2025},
}

@article{kurtukovaComplexCasesSource2022,
	title = {Complex {Cases} of {Source} {Code} {Authorship} {Identification} {Using} a {Hybrid} {Deep} {Neural} {Network}},
	volume = {14},
	copyright = {https://creativecommons.org/licenses/by/3.0/},
	issn = {1999-5903},
	url = {https://www.mdpi.com/1999-5903/14/10/287},
	doi = {10.3390/fi14100287},
	language = {en},
	number = {10},
	urldate = {2026-12-10},
	journal = {Future Internet},
	publisher = {Multidisciplinary Digital Publishing Institute},
	author = {Kurtukova, Anna and Romanov, Aleksandr and Shelupanov, Alexander and Fedotova, Anastasia},
	month = oct,
	year = {2022},
	pages = {287},
}

@inproceedings{tihanyiHiddenDNALLMGenerated2026,
	address = {New York, NY, USA},
	series = {{LLM4Code} '26},
	title = {The {Hidden} {DNA} of {LLM}-{Generated} {JavaScript}: {Structural} {Patterns} {Enable} {High}-{Accuracy} {Authorship} {Attribution}},
	isbn = {979-8-4007-2412-1},
	shorttitle = {The {Hidden} {DNA} of {LLM}-{Generated} {JavaScript}},
	url = {https://dl.acm.org/doi/10.1145/3786181.3788707},
	doi = {10.1145/3786181.3788707},
	urldate = {2026-07-07},
	booktitle = {Proceedings of the 3rd {International} {Workshop} on {Large} {Language} {Models} {For} {Code}},
	publisher = {Association for Computing Machinery},
	author = {Tihanyi, Norbert and Cherif, Bilel and Dubniczky, Richard A. and Ferrag, Mohamed Amine and Balkanyi, Lajos and Bisztray, Tamas},
	year = {2026},
	pages = {42--50},
}

@inproceedings{bisztrayKnowWhichLLM2026,
	address = {New York, NY, USA},
	series = {{AISec} '25},
	title = {I {Know} {Which} {LLM} {Wrote} {Your} {Code} {Last} {Summer}: {LLM} generated {Code} {Stylometry} for {Authorship} {Attribution}},
	isbn = {979-8-4007-1895-3},
	shorttitle = {I {Know} {Which} {LLM} {Wrote} {Your} {Code} {Last} {Summer}},
	url = {https://dl.acm.org/doi/10.1145/3733799.3762964},
	doi = {10.1145/3733799.3762964},
	urldate = {2026-07-07},
	booktitle = {Proceedings of the 18th {ACM} {Workshop} on {Artificial} {Intelligence} and {Security}},
	publisher = {Association for Computing Machinery},
	author = {Bisztray, Tamas and Cherif, Bilel and Dubniczky, Richard A. and Gruschka, Nils and Borsos, Bertalan and Ferrag, Mohamed Amine and Kovacs, Attila and Mavroeidis, Vasileios and Tihanyi, Norbert},
	month = dec,
	year = {2026},
	pages = {28--39},
}

@inproceedings{omanProgrammingStyleAuthorship1989,
	address = {New York, NY, USA},
	series = {{CSC} '89},
	title = {Programming style authorship analysis},
	isbn = {978-0-89791-299-0},
	url = {https://dl.acm.org/doi/10.1145/75427.75469},
	doi = {10.1145/75427.75469},
	urldate = {2026-07-07},
	booktitle = {Proceedings of the 17th conference on {ACM} {Annual} {Computer} {Science} {Conference}},
	publisher = {Association for Computing Machinery},
	author = {Oman, P. W. and Cook, C. R.},
	month = feb,
	year = {1989},
	pages = {320--326},
}

@misc{guoCodeFingerprintsDisentangled2026,
	title = {Code {Fingerprints}: {Disentangled} {Attribution} of {LLM}-{Generated} {Code}},
	shorttitle = {Code {Fingerprints}},
	url = {http://arxiv.org/abs/2603.04212},
	doi = {10.48550/arXiv.2603.04212},
	urldate = {2026-07-06},
	publisher = {arXiv},
	author = {Guo, Jiaxun and Yang, Ziyuan and Sun, Mengyu and Wang, Hui and Lu, Jingfeng and Zhang, Yi},
	month = mar,
	year = {2026},
	note = {arXiv:2603.04212 [cs.SE]},
}

@inproceedings{orelCoDetM4DetectingMachineGenerated2025,
	address = {Vienna, Austria},
	title = {{CoDet}-{M4}: {Detecting} {Machine}-{Generated} {Code} in {Multi}-{Lingual}, {Multi}-{Generator} and {Multi}-{Domain} {Settings}},
	isbn = {979-8-89176-256-5},
	shorttitle = {{CoDet}-{M4}},
	url = {https://aclanthology.org/2025.findings-acl.550/},
	doi = {10.18653/v1/2025.findings-acl.550},
	urldate = {2026-07-06},
	booktitle = {Findings of the {Association} for {Computational} {Linguistics}: {ACL} 2025},
	publisher = {Association for Computational Linguistics},
	author = {Orel, Daniil and Azizov, Dilshod and Nakov, Preslav},
	editor = {Che, Wanxiang and Nabende, Joyce and Shutova, Ekaterina and Pilehvar, Mohammad Taher},
	year = {2025},
	pages = {10570--10593},
}

@misc{beltagyLongformerLongDocumentTransformer2020,
	title = {Longformer: {The} {Long}-{Document} {Transformer}},
	shorttitle = {Longformer},
	url = {http://arxiv.org/abs/2004.05150},
	doi = {10.48550/arXiv.2004.05150},
	urldate = {2025-06-14},
	publisher = {arXiv},
	author = {Beltagy, Iz and Peters, Matthew E. and Cohan, Arman},
	month = dec,
	year = {2020},
	note = {arXiv:2004.05150 [cs]},
}

@inproceedings{devlinBERTPretrainingDeep2019,
	address = {Minneapolis, Minnesota},
	title = {{BERT}: {Pre}-training of {Deep} {Bidirectional} {Transformers} for {Language} {Understanding}},
	shorttitle = {{BERT}},
	url = {https://aclanthology.org/N19-1423/},
	doi = {10.18653/v1/N19-1423},
	urldate = {2025-06-11},
	booktitle = {Proceedings of the 2019 {Conference} of the {North} {American} {Chapter} of the {Association} for {Computational} {Linguistics}: {Human} {Language} {Technologies}, {Volume} 1 ({Long} and {Short} {Papers})},
	publisher = {Association for Computational Linguistics},
	author = {Devlin, Jacob and Chang, Ming-Wei and Lee, Kenton and Toutanova, Kristina},
	editor = {Burstein, Jill and Doran, Christy and Solorio, Thamar},
	month = jun,
	year = {2019},
	pages = {4171--4186},
}

@article{abuhamadCodeAuthorshipIdentification2019,
	title = {Code authorship identification using convolutional neural networks},
	volume = {95},
	issn = {0167-739X},
	url = {https://www.sciencedirect.com/science/article/pii/S0167739X18315528},
	doi = {10.1016/j.future.2018.12.038},
	urldate = {2025-06-10},
	journal = {Future Generation Computer Systems},
	author = {Abuhamad, Mohammed and Rhim, Ji-su and AbuHmed, Tamer and Ullah, Sana and Kang, Sanggil and Nyang, DaeHun},
	month = jun,
	year = {2019},
	pages = {104--115},
}

@article{grayIdentifyingAuthorshipMalicious2024,
	title = {Identifying {Authorship} in {Malicious} {Binaries}: {Features}, {Challenges} \& {Datasets}},
	volume = {56},
	issn = {0360-0300},
	shorttitle = {Identifying {Authorship} in {Malicious} {Binaries}},
	url = {https://doi.org/10.1145/3653973},
	doi = {10.1145/3653973},
	number = {8},
	urldate = {2025-06-10},
	journal = {ACM Comput. Surv.},
	author = {Gray, Jason and Sgandurra, Daniele and Cavallaro, Lorenzo and Blasco Alis, Jorge},
	month = apr,
	year = {2024},
	pages = {212:1--212:36},
}

@misc{suhEmpiricalStudyAutomatically2024,
	title = {An {Empirical} {Study} on {Automatically} {Detecting} {AI}-{Generated} {Source} {Code}: {How} {Far} {Are} {We}?},
	shorttitle = {An {Empirical} {Study} on {Automatically} {Detecting} {AI}-{Generated} {Source} {Code}},
	url = {http://arxiv.org/abs/2411.04299},
	doi = {10.48550/arXiv.2411.04299},
	urldate = {2025-06-01},
	publisher = {arXiv},
	author = {Suh, Hyunjae and Tafreshipour, Mahan and Li, Jiawei and Bhattiprolu, Adithya and Ahmed, Iftekhar},
	month = nov,
	year = {2024},
	note = {arXiv:2411.04299 [cs]
version: 1},
}

@misc{panAssessingAIDetectors2024,
	title = {Assessing {AI} {Detectors} in {Identifying} {AI}-{Generated} {Code}: {Implications} for {Education}},
	shorttitle = {Assessing {AI} {Detectors} in {Identifying} {AI}-{Generated} {Code}},
	url = {http://arxiv.org/abs/2401.03676},
	doi = {10.48550/arXiv.2401.03676},
	urldate = {2025-06-01},
	publisher = {arXiv},
	author = {Pan, Wei Hung and Chok, Ming Jie and Wong, Jonathan Leong Shan and Shin, Yung Xin and Poon, Yeong Shian and Yang, Zhou and Chong, Chun Yong and Lo, David and Lim, Mei Kuan},
	month = jan,
	year = {2024},
	note = {arXiv:2401.03676 [cs]},
}

@misc{parkDetectionLLMParaphrasedCode2025,
	title = {Detection of {LLM}-{Paraphrased} {Code} and {Identification} of the {Responsible} {LLM} {Using} {Coding} {Style} {Features}},
	url = {http://arxiv.org/abs/2502.17749},
	doi = {10.48550/arXiv.2502.17749},
	urldate = {2025-06-01},
	publisher = {arXiv},
	author = {Park, Shinwoo and Jin, Hyundong and Cha, Jeong-won and Han, Yo-Sub},
	month = feb,
	year = {2025},
	note = {arXiv:2502.17749 [cs]
version: 2},
}

@article{nguyenGPTSnifferCodeBERTbasedClassifier2024,
	title = {{GPTSniffer}: {A} {CodeBERT}-based classifier to detect source code written by {ChatGPT}},
	volume = {214},
	issn = {0164-1212},
	shorttitle = {{GPTSniffer}},
	url = {https://www.sciencedirect.com/science/article/pii/S0164121224001043},
	doi = {10.1016/j.jss.2024.112059},
	urldate = {2025-06-01},
	journal = {Journal of Systems and Software},
	author = {Nguyen, Phuong T. and Di Rocco, Juri and Di Sipio, Claudio and Rubei, Riccardo and Di Ruscio, Davide and Di Penta, Massimiliano},
	month = aug,
	year = {2024},
	pages = {112059},
}

@inproceedings{abuhamadLargeScaleLanguageObliviousCode2018,
	address = {New York, NY, USA},
	series = {{CCS} '18},
	title = {Large-{Scale} and {Language}-{Oblivious} {Code} {Authorship} {Identification}},
	isbn = {978-1-4503-5693-0},
	url = {https://dl.acm.org/doi/10.1145/3243734.3243738},
	doi = {10.1145/3243734.3243738},
	urldate = {2025-05-31},
	booktitle = {Proceedings of the 2018 {ACM} {SIGSAC} {Conference} on {Computer} and {Communications} {Security}},
	publisher = {Association for Computing Machinery},
	author = {Abuhamad, Mohammed and AbuHmed, Tamer and Mohaisen, Aziz and Nyang, DaeHun},
	month = oct,
	year = {2018},
	pages = {101--114},
}

@article{frantzeskouExaminingSignificanceHighlevel2008,
	title = {Examining the significance of high-level programming features in source code author classification},
	volume = {81},
	issn = {0164-1212},
	url = {https://doi.org/10.1016/j.jss.2007.03.004},
	doi = {10.1016/j.jss.2007.03.004},
	number = {3},
	urldate = {2025-05-31},
	journal = {J. Syst. Softw.},
	author = {Frantzeskou, Georgia and MacDonell, Stephen and Stamatatos, Efstathios and Gritzalis, Stefanos},
	month = mar,
	year = {2008},
	pages = {447--460},
}

@inproceedings{rosenblumWhoWroteThis2011,
	address = {Berlin, Heidelberg},
	title = {Who {Wrote} {This} {Code}? {Identifying} the {Authors} of {Program} {Binaries}},
	isbn = {978-3-642-23822-2},
	shorttitle = {Who {Wrote} {This} {Code}?},
	doi = {10.1007/978-3-642-23822-2_10},
	language = {en},
	booktitle = {Computer {Security} – {ESORICS} 2011},
	publisher = {Springer},
	author = {Rosenblum, Nathan and Zhu, Xiaojin and Miller, Barton P.},
	editor = {Atluri, Vijay and Diaz, Claudia},
	year = {2011},
	pages = {172--189},
}

@inproceedings{guoMethodSourceCode2022,
	address = {Singapore},
	title = {A {Method} of {Source} {Code} {Authorship} {Attribution} {Based} on {Graph} {Neural} {Network}},
	isbn = {978-981-16-6372-7},
	doi = {10.1007/978-981-16-6372-7_70},
	language = {en},
	booktitle = {Proceedings of 2021 {Chinese} {Intelligent} {Automation} {Conference}},
	publisher = {Springer},
	author = {Guo, Dixiao and Zhou, Anmin and Liu, Liang and Liao, Shan and Zhang, Lei},
	editor = {Deng, Zhidong},
	year = {2022},
	pages = {645--657},
}

@article{kalgutkarCodeAuthorshipAttribution2020,
	title = {Code {Authorship} {Attribution}: {Methods} and {Challenges}},
	volume = {52},
	issn = {0360-0300, 1557-7341},
	shorttitle = {Code {Authorship} {Attribution}},
	url = {https://dl.acm.org/doi/10.1145/3292577},
	doi = {10.1145/3292577},
	language = {en},
	number = {1},
	urldate = {2025-05-31},
	journal = {ACM Computing Surveys},
	author = {Kalgutkar, Vaibhavi and Kaur, Ratinder and Gonzalez, Hugo and Stakhanova, Natalia and Matyukhina, Alina},
	month = jan,
	year = {2020},
	pages = {1--36},
}

@misc{songBinMLMBinaryAuthorship2022,
	title = {{BinMLM}: {Binary} {Authorship} {Verification} with {Flow}-aware {Mixture}-of-{Shared} {Language} {Model}},
	shorttitle = {{BinMLM}},
	url = {http://arxiv.org/abs/2203.04472},
	doi = {10.48550/arXiv.2203.04472},
	urldate = {2025-05-31},
	publisher = {arXiv},
	author = {Song, Qige and Zhang, Yongzheng and Ouyang, Linshu and Chen, Yige},
	month = mar,
	year = {2022},
	note = {arXiv:2203.04472 [cs]},
}

@article{abuhamadLargescaleRobustCode2021,
	title = {Large-scale and {Robust} {Code} {Authorship} {Identification} with {Deep} {Feature} {Learning}},
	volume = {24},
	issn = {2471-2566},
	url = {https://dl.acm.org/doi/10.1145/3461666},
	doi = {10.1145/3461666},
	number = {4},
	urldate = {2025-05-30},
	journal = {ACM Trans. Priv. Secur.},
	author = {Abuhamad, Mohammed and Abuhmed, Tamer and Mohaisen, David and Nyang, Daehun},
	month = jul,
	year = {2021},
	pages = {23:1--23:35},
}

@inproceedings{frantzeskouSourceCodeAuthor2006,
	address = {Boston, MA},
	title = {Source {Code} {Author} {Identification} {Based} on {N}-gram {Author} {Profiles}},
	isbn = {978-0-387-34224-5},
	doi = {10.1007/0-387-34224-9_59},
	language = {en},
	booktitle = {Artificial {Intelligence} {Applications} and {Innovations}},
	publisher = {Springer US},
	author = {Frantzeskou, Georgia and Stamatatos, Efstathios and Gritzalis, Stefanos and Katsikas, Sokratis},
	editor = {Maglogiannis, Ilias and Karpouzis, Kostas and Bramer, Max},
	year = {2006},
	pages = {508--515},
}

@inproceedings{frantzeskouEffectiveIdentificationSource2006,
	address = {New York, NY, USA},
	series = {{ICSE} '06},
	title = {Effective identification of source code authors using byte-level information},
	isbn = {978-1-59593-375-1},
	url = {https://doi.org/10.1145/1134285.1134445},
	doi = {10.1145/1134285.1134445},
	urldate = {2025-05-30},
	booktitle = {Proceedings of the 28th international conference on {Software} engineering},
	publisher = {Association for Computing Machinery},
	author = {Frantzeskou, Georgia and Stamatatos, Efstathios and Gritzalis, Stefanos and Katsikas, Sokratis},
	month = may,
	year = {2006},
	pages = {893--896},
}

@article{frantzeskouIdentifyingAuthorshipByteLevel2007,
	title = {Identifying {Authorship} by {Byte}-{Level} {N}-{Grams}: {The} {Source} {Code} {Author} {Profile} ({SCAP}) {Method}},
	volume = {6},
	language = {en},
	number = {1},
	author = {Frantzeskou, Georgia and Stamatatos, Efstathios and Gritzalis, Stefanos and Chaski, Carole E and Howald, Blake Stephen},
	year = {2007},
}

@inproceedings{caliskanWhenCodingStyle2018,
	address = {San Diego, CA},
	title = {When {Coding} {Style} {Survives} {Compilation}: {De}-anonymizing {Programmers} from {Executable} {Binaries}},
	isbn = {978-1-891562-49-5},
	shorttitle = {When {Coding} {Style} {Survives} {Compilation}},
	url = {https://www.ndss-symposium.org/wp-content/uploads/2018/02/ndss2018_06B-2_Caliskan_paper.pdf},
	doi = {10.14722/ndss.2018.23304},
	language = {en},
	urldate = {2025-05-30},
	booktitle = {Proceedings 2018 {Network} and {Distributed} {System} {Security} {Symposium}},
	publisher = {Internet Society},
	author = {Caliskan, Aylin and Yamaguchi, Fabian and Dauber, Edwin and Harang, Richard and Rieck, Konrad and Greenstadt, Rachel and Narayanan, Arvind},
	year = {2018},
}

@article{koppelComputationalMethodsAuthorship2009,
	title = {Computational methods in authorship attribution},
	volume = {60},
	copyright = {© 2008 ASIS\&T},
	issn = {1532-2890},
	url = {https://onlinelibrary.wiley.com/doi/abs/10.1002/asi.20961},
	doi = {10.1002/asi.20961},
	language = {en},
	number = {1},
	urldate = {2025-05-30},
	journal = {Journal of the American Society for Information Science and Technology},
	author = {Koppel, Moshe and Schler, Jonathan and Argamon, Shlomo},
	year = {2009},
	note = {\_eprint: https://onlinelibrary.wiley.com/doi/pdf/10.1002/asi.20961},
	pages = {9--26},
}

@inproceedings{caliskan-islamDeanonymizingProgrammersCode2015,
	title = {De-anonymizing {Programmers} via {Code} {Stylometry}},
	isbn = {978-1-939133-11-3},
	url = {https://www.usenix.org/conference/usenixsecurity15/technical-sessions/presentation/caliskan-islam},
	language = {en},
	urldate = {2025-05-30},
	author = {Caliskan-Islam, Aylin and Harang, Richard and Liu, Andrew and Narayanan, Arvind and Voss, Clare and Yamaguchi, Fabian and Greenstadt, Rachel},
	year = {2015},
	pages = {255--270},
}

@misc{huangAuthorshipAttributionEra2025,
	title = {Authorship {Attribution} in the {Era} of {LLMs}: {Problems}, {Methodologies}, and {Challenges}},
	shorttitle = {Authorship {Attribution} in the {Era} of {LLMs}},
	url = {http://arxiv.org/abs/2408.08946},
	doi = {10.48550/arXiv.2408.08946},
	urldate = {2025-05-29},
	publisher = {arXiv},
	author = {Huang, Baixiang and Chen, Canyu and Shu, Kai},
	month = jan,
	year = {2025},
	note = {arXiv:2408.08946 [cs]
version: 2},
}

@misc{xuCodeVisionDetectingLLMGenerated2025,
	title = {{CodeVision}: {Detecting} {LLM}-{Generated} {Code} {Using} {2D} {Token} {Probability} {Maps} and {Vision} {Models}},
	shorttitle = {{CodeVision}},
	url = {http://arxiv.org/abs/2501.03288},
	doi = {10.48550/arXiv.2501.03288},
	urldate = {2025-05-29},
	publisher = {arXiv},
	author = {Xu, Zhenyu and Sheng, Victor S.},
	month = jan,
	year = {2025},
	note = {arXiv:2501.03288 [cs]
version: 1},
}

@misc{choiCanFindYou2025,
	title = {I {Can} {Find} {You} in {Seconds}! {Leveraging} {Large} {Language} {Models} for {Code} {Authorship} {Attribution}},
	url = {http://arxiv.org/abs/2501.08165},
	doi = {10.48550/arXiv.2501.08165},
	urldate = {2025-05-29},
	publisher = {arXiv},
	author = {Choi, Soohyeon and Tan, Yong Kiam and Meng, Mark Huasong and Ragab, Mohamed and Mondal, Soumik and Mohaisen, David and Aung, Khin Mi Mi},
	month = jan,
	year = {2025},
	note = {arXiv:2501.08165 [cs]
version: 1},
}

@inproceedings{kumarageNeuralAuthorshipAttribution2023,
	title = {Neural {Authorship} {Attribution}: {Stylometric} {Analysis} on {Large} {Language} {Models}},
	isbn = {979-8-3503-0869-3},
	shorttitle = {Neural {Authorship} {Attribution}},
	url = {https://www.computer.org/csdl/proceedings-article/cyberc/2023/086900a051/1UIBuCXfeSY},
	doi = {10.1109/CyberC58899.2023.00019},
	language = {English},
	urldate = {2025-05-29},
	publisher = {IEEE Computer Society},
	author = {Kumarage, Tharindu and Liu, Huan},
	month = nov,
	year = {2023},
	pages = {51--54},
}

@article{heAuthorshipAttributionMethods2024,
	title = {Authorship {Attribution} {Methods}, {Challenges}, and {Future} {Research} {Directions}: {A} {Comprehensive} {Survey}},
	volume = {15},
	copyright = {http://creativecommons.org/licenses/by/3.0/},
	issn = {2078-2489},
	shorttitle = {Authorship {Attribution} {Methods}, {Challenges}, and {Future} {Research} {Directions}},
	url = {https://www.mdpi.com/2078-2489/15/3/131},
	doi = {10.3390/info15030131},
	language = {en},
	number = {3},
	urldate = {2025-05-28},
	journal = {Information},
	publisher = {Multidisciplinary Digital Publishing Institute},
	author = {He, Xie and Lashkari, Arash Habibi and Vombatkere, Nikhill and Sharma, Dilli Prasad},
	month = mar,
	year = {2024},
	note = {Number: 3},
	pages = {131},
}

@misc{mcgovernYourLargeLanguage2024,
	title = {Your {Large} {Language} {Models} {Are} {Leaving} {Fingerprints}},
	url = {http://arxiv.org/abs/2405.14057},
	doi = {10.48550/arXiv.2405.14057},
	urldate = {2025-05-28},
	publisher = {arXiv},
	author = {McGovern, Hope and Stureborg, Rickard and Suhara, Yoshi and Alikaniotis, Dimitris},
	month = may,
	year = {2024},
	note = {arXiv:2405.14057 [cs]},
}

@misc{bittonDetectingStylisticFingerprints2025,
	title = {Detecting {Stylistic} {Fingerprints} of {Large} {Language} {Models}},
	url = {http://arxiv.org/abs/2503.01659},
	doi = {10.48550/arXiv.2503.01659},
	urldate = {2025-05-28},
	publisher = {arXiv},
	author = {Bitton, Yehonatan and Bitton, Elad and Nisan, Shai},
	month = mar,
	year = {2025},
	note = {arXiv:2503.01659 [cs]
version: 1},
}

@misc{kumarageSurveyAIgeneratedText2024,
	title = {A {Survey} of {AI}-generated {Text} {Forensic} {Systems}: {Detection}, {Attribution}, and {Characterization}},
	shorttitle = {A {Survey} of {AI}-generated {Text} {Forensic} {Systems}},
	url = {http://arxiv.org/abs/2403.01152},
	doi = {10.48550/arXiv.2403.01152},
	urldate = {2025-05-28},
	publisher = {arXiv},
	author = {Kumarage, Tharindu and Agrawal, Garima and Sheth, Paras and Moraffah, Raha and Chadha, Aman and Garland, Joshua and Liu, Huan},
	month = mar,
	year = {2024},
	note = {arXiv:2403.01152 [cs]
version: 1},
}

\appendix
\section{Open Science}
\label{app:open-science}

All artifacts needed to reproduce our results are publicly available at \url{https://github.com/LLM-GoAsm-Dataset}.

The repository contains the complete LLM-GoAsm dataset: the 5{,}000 Go programs used in our experiments, generated by five LLMs for 1{,}000 task--modifier pairs, each in four representations (source code, source-linked assembly, simplified source-linked assembly, and non-optimized simplified assembly). The released dataset also includes outputs from three additional generators for the same task--modifier pairs, which we did not use in this study. The dataset JSON lists are available as the latest release of the linked repository.

We also release the generation pipeline. This includes the category pre-prompts, the base tasks and modifiers, and the scripts that query the models through OpenRouter, check that each program builds, and extract the assembly with \texttt{go tool objdump}. The training and evaluation scripts cover the conventional classifiers, the fine-tuned transformers, and the probability fusion with its McNemar tests. They use the same prompt-grouped train--validation split (seed 42) as the paper, so every number in Tables~\ref{tab:fusion} and~\ref{tab:llm_attribution_go_assembly} can be recomputed.

After acceptance, we will publish the fine-tuned BERT, CodeBERT, and CodeT5 checkpoints on Hugging Face. There will be one set for each of three representations: Go source code, simplified source-linked assembly, and non-optimized simplified assembly. Until then, reviewers can retrain these models with the released scripts.

\end{document}